%% file: main.tex
\documentclass[11pt]{article}

\usepackage{amsmath}
\usepackage{amssymb}
\usepackage{multirow}
\usepackage{booktabs,threeparttable}
\usepackage{longtable,array,calc,etoolbox}
\usepackage{graphicx}
\usepackage{xcolor}
\usepackage{url}

\IfFileExists{stmaryrd.sty}{%
  \usepackage{stmaryrd}%
}{%
  \newcommand{\llbracket}{[\![}%
  \newcommand{\rrbracket}{]\!]}%
}

\usepackage[ruled,noend]{algorithm2e}

\usepackage[margin=1in]{geometry}
\usepackage{amsthm}
\usepackage[round,authoryear]{natbib}
\usepackage[hidelinks]{hyperref}
\usepackage{cleveref}

\newtheorem{theorem}{Theorem}[section]
\theoremstyle{plain}
\newtheorem{assumption}{Assumption}[section]
\theoremstyle{remark}
\newtheorem{remark}{Remark}

\date{}

\graphicspath{{./}{./art/}{./figures/}}
\hypersetup{pdftitle={SIRI: Tensor Rank Selection via Stability Index with Random Initializations},pdfauthor={Mengyu Wang; Chenxin Zheng; Wei Zhong},pdfkeywords={CANDECOMP/PARAFAC decomposition; Nonconvex optimization; Random initialization; Stability; Tensor rank selection}}
\begin{document}

\title{SIRI: Tensor Rank Selection via Stability Index with Random Initializations}

\author{MENGYU WANG, CHENXIN ZHENG\\[2pt]
\small Department of Statistics and Data Science, School of Economics,\\[-2pt]
\small Xiamen University, Xiamen 361005, China\\[7pt]
WEI ZHONG\\[2pt]
\small Department of Statistics and Data Science, School of Economics and\\[-2pt]
\small Wang Yanan Institute for Studies in Economics,\\[-2pt]
\small Xiamen University, Xiamen 361005, China\\[-2pt]
\small wzhong@xmu.edu.cn}
\maketitle

\begin{abstract}
Selecting the rank of high-order tensors is a fundamental yet ill-posed problem, further complicated by the nonconvexity of tensor optimization. We propose the stability index with random initializations, an approach that turns the sensitivity of nonconvex tensor optimization to random initializations, typically treated as a computational nuisance, into a statistical signal for tensor rank selection. For each candidate rank, the method repeatedly fits the model from independent random initializations and compares the resulting factor structures across runs. These comparisons yield a reproducibility index that reflects the stability of the fitted factors at that rank. The method then selects the rank at which reproducibility shows the largest decline as the rank increases. For a fixed data set and fitting procedure, we establish a finite-run error bound relative to a population rank-selection target. Under a Gaussian denoising model, we derive an upper bound on the rank-selection error probability and establish the rank selection consistency as the tensor dimension increases. Simulations and applications to fluorescence spectroscopy and tensor regression illustrate the rank-selection performance of the proposed method and the reproducibility of the selected factors.
\end{abstract}

\noindent%

\input{section/section_1_intro}
\input{section/section_2_preliminary}

\input{section/section_3_method_algo_adjusted}

\input{section/section_4_theory}
\input{section/section_5_numerical}

\section{Discussion}
\label{sec:discussion}
We proposed SIRI, a framework that turns the variation in fitted tensor decompositions across random initializations from a computational nuisance into a signal for CP rank selection. SIRI uses pairwise similarities between fitted factor structures across all tensor modes to construct a reproducibility index at each candidate rank. It then selects the rank with the largest normalized decline in this index. We established a finite-run error bound for a population rank-selection target and rank-selection consistency under a Gaussian tensor denoising model and a specified fitting procedure. The numerical results illustrated the rank-selection performance of SIRI and the reproducibility of its fitted factors.

The present work suggests several directions for future research. The rank-selection consistency result is established under a specific tensor model and fitting procedure. Extending the analysis to more general factor structures and fitting procedures would help clarify when SIRI recovers the true rank. It would also be of interest to extend the framework to other tensor decompositions, such as Tucker and tensor train models \citep{ballard2025tensor}, where different forms of nonuniqueness must be addressed when comparing fitted structures across runs. Randomness can enter a statistical analysis through the data or the formulation of the fitting problem. The data may be resampled or split, as in the bootstrap, bagging, stability selection, and multiple data splitting \citep{efron1992bootstrap,breiman1996bagging,meinshausen2010stability,dai2023false}. The fitting problem may be randomized through feature subsets, projections, or auxiliary variables \citep{ho1998random,ahfock2021statistical,ren2024derandomised}. SIRI instead uses randomness in the fitting algorithm to assess the reproducibility of fitted structures on the same data and fitting problem. This idea may be extended to other nonconvex and highly overparameterized latent-structure models, where the reproducibility of components or groups across randomized fits can inform the choice of model complexity.

\bibliographystyle{agsm}
\bibliography{bibbb}
\end{document}

%% file: section/section_1_intro.tex
\section{Introduction}
Tensors arise naturally in scientific studies, where their low-rank structure encodes interpretable latent components \citep{kolda2009tensor,zhou2013tensor,anandkumar2014tensor,sidiropoulos2017tensor,bi2018multilayer}. In the CANDECOMP/PARAFAC (CP) decomposition, a signal tensor is represented as a sum of rank-one components, and its CP rank is the smallest number of components required for such a representation. A representative example of such a decomposition arises in excitation-emission matrix (EEM) fluorescence spectroscopy \citep{bro2003new,ballard2025tensor}, in which data are recorded across excitation and emission wavelengths, and the latent rank-one components correspond to different chemical constituents. In practice, scientific conclusions from EEM data rely strongly on choosing an appropriate tensor rank, including tasks such as identifying fluorophores and estimating their relative contributions. Underestimating the rank can mask chemical signals, whereas overestimating it can yield unstable decompositions that vary across independent runs, compromising reproducibility and interpretability \citep{yu2013stability,adali2022reproducibility}. Beyond spectroscopy, this challenge arises across modern tensor applications, from general low-rank tensor estimation \citep{sun2017provable,tang2020individualized,deng2023correlation} to tensor regression and other supervised learning tasks \citep{zhou2013tensor,chen2024semi,bu2025improving}, where determining the appropriate model complexity is equally vital.

Determining the CP rank is, however, computationally NP-hard \citep{haastad1990tensor} and theoretically ill-posed, as the set of tensors with fixed rank is not closed \citep{de2008tensor}. Tensor model fitting is further complicated by nonconvexity, as different initializations can lead to different fitted factor structures. To address this, performing multiple runs from random initializations and retaining the solution with the smallest loss has become the standard practice \citep{kolda2009tensor,zhou2013tensor}. However, this approach treats variation across fits merely as a computational nuisance, ignoring information about the reproducibility of the fitted factors. Existing methods for tensor rank selection also face limitations. Core consistency diagnostics assess the multilinear structure of a fitted model but lack statistical guarantees and are sensitive to noise \citep{bro2003new}. Bayesian automatic relevance determination identifies unnecessary components through prior distributions on the model parameters, but its results depend on the choice of these priors \citep{morup2009automatic}. Classical information criteria such as Akaike Information Criterion (AIC) or Bayesian Information Criterion (BIC) balance model fit against model complexity but often struggle in high-dimensional multiway settings, where the effective degrees of freedom are difficult to characterize \citep{sun2017provable,wang2020learning}. In the tensor regression literature, \cite{bu2025improving} proposed an optimal model-averaging strategy to mitigate rank misspecification and \cite{luo2024tensor} demonstrated that Riemannian gradient descent can tolerate over-parameterization without compromising reconstruction rates. Yet, mitigating the effects of rank misspecification is different from selecting a CP rank from the data.

We argue that the variation across fits is, in fact, a source of information about model complexity. While stability principles have proven effective in tasks such as prediction \citep{breiman1996bagging}, nonnegative matrix factorization \citep{brunet2004metagenes,wu2016stability}, and variable selection \citep{meinshausen2010stability}, the variation across fits in nonconvex tensor models is not yet fully understood. We consider how the reproducibility of the fitted factor structures changes with the candidate rank. A rank that is too small can also produce reproducible fits, as repeated runs may consistently recover the dominant components. We therefore use changes in reproducibility across candidate ranks, rather than selecting the rank with the highest stability. At the true rank, repeated fits recover a stable component structure, whereas over-parameterization introduces redundant components that can vary across fits. Motivated by these observations, we propose the stability index with random initializations (SIRI) for CP rank selection.

SIRI makes three contributions. First, we develop a framework for selecting the CP rank based on the reproducibility of fitted factor structures. For each candidate rank, we obtain multiple fits from independent random initializations and compare their factor structures by combining factor similarities across modes and matching components across fits. We summarize the results of these comparisons in a reproducibility index for each rank. The selected rank is determined by the largest decline in this index relative to the increase in rank. Because the framework uses fitted factors, it can be applied with different CP fitting procedures. Second, we establish finite-run and asymptotic guarantees for rank selection. For a fixed data set and fitting procedure, we derive an upper bound on the probability that the selected rank differs from a population target determined by the fitting distributions. Under a Gaussian tensor denoising model, we show that factor structures can remain reproducible at or below the true CP rank, whereas they become less reproducible above the true rank. Using these results, we derive an upper bound on the probability that SIRI selects an incorrect rank and establish its consistency as the tensor dimension increases. Third, we evaluate the rank-selection performance of SIRI against benchmark methods through simulations and real-data applications. The fluorescence spectroscopy applications assess whether the selected decompositions recover known chemical components, and three tensor regression applications further assess prediction performance.

The rest of the article is organized as follows. \Cref{sec:preliminaries} introduces the notation, CP decomposition, and the rank-selection problem. \Cref{sec:siri} presents the SIRI framework and rank-selection procedure. \Cref{sec:theory} establishes finite-run reliability and rank-selection consistency. \Cref{sec:exp} reports simulation studies and applications to fluorescence spectroscopy and tensor regression. \Cref{sec:discussion} concludes the article. Proofs and additional numerical results are provided in the Supplementary Material.

%% file: section/section_2_preliminary.tex
\section{Preliminaries}
\label{sec:preliminaries}

\subsection{Notation}
We adopt standard tensor notation \citep{kolda2009tensor}. We denote tensors by calligraphic capital letters such as $\mathcal{X}, \mathcal{Y}$, matrices by boldface capital letters $\mathbf{X}, \mathbf{Y}$, and vectors by lowercase boldface letters $\mathbf{x}, \mathbf{y}$. The Euclidean norm of $\mathbf{x}$ is denoted by $\|\mathbf{x}\|_2$. Let $\mathcal{X} \in \mathbb{R}^{I_1 \times \cdots \times I_N}$ be an $N$th-order tensor. The inner product of two tensors $\mathcal{X}, \mathcal{Y}$ with the same size is defined as $\langle \mathcal{X}, \mathcal{Y} \rangle = \sum_{i_1, \dots, i_N} x_{i_1 \dots i_N} y_{i_1 \dots i_N}$, inducing the Frobenius norm $\|\mathcal{X}\|_F = \sqrt{\langle \mathcal{X}, \mathcal{X} \rangle}$.

\subsection{CP Decomposition and Identifiability}
We focus on the CANDECOMP/PARAFAC (CP) model, which approximates an $N$th-order tensor as a sum of rank-one components: $\mathcal X  \approx \llbracket\boldsymbol\lambda;\mathbf B^{(1)},\ldots,\mathbf B^{(N)}\rrbracket=\sum_{j=1}^{r}\lambda_j\,\mathbf b_j^{(1)}\circ\cdots\circ\mathbf b_j^{(N)}$, where $r$ is the candidate rank, $\circ$ denotes the outer product, $\boldsymbol\lambda=(\lambda_1,\ldots,\lambda_r)^\top$, and $\mathbf B^{(n)}=[\mathbf b_1^{(n)},\ldots,\mathbf b_r^{(n)}]\in\mathbb R^{I_n\times r}$ is the factor matrix for mode $n$. The CP rank of the signal tensor, denoted by $R_0$, is the smallest number of rank-one components needed to represent it exactly. Under suitable conditions, a CP decomposition is essentially unique, with only permutation, scaling, and sign ambiguities \citep{kruskal1977three,sidiropoulos2000uniqueness}. To remove the scaling ambiguity, we normalize the factor vectors so that $\|\mathbf b_j^{(n)}\|_2=1$ for all $j$ and $n$.

\subsection{Problem Formulation}
Let $\mathcal X^\star$ denote the tensor parameter of interest, and let $\mathcal D$ denote the observed data. Our goal is to estimate the CP rank $R_0$ of $\mathcal X^\star$. We write $\ell(\mathcal X;\mathcal D)$ for the empirical loss. For tensor denoising, $\mathcal D=\mathcal Y$ is the observed tensor and $\ell(\mathcal X;\mathcal Y)=\frac12\|\mathcal Y-\mathcal X\|_F^2$. For tensor completion with observed index set $\Omega$, $\ell(\mathcal X;\mathcal D)=\frac12\|\mathcal P_\Omega(\mathcal Y-\mathcal X)\|_F^2$, where $\mathcal P_\Omega$ retains the observed entries and sets the others to zero. For generalized linear tensor regression with tensor predictors $\mathcal T_i$ and responses $y_i$, $i=1,\ldots,n$, the loss is $\ell(\mathcal X;\mathcal D)=n^{-1}\sum_{i=1}^n\phi(y_i,\langle\mathcal T_i,\mathcal X\rangle)$, where $\phi$ is the negative log-likelihood for one observation, such as the logistic or Poisson loss. For a candidate rank $r$, we fit an $r$-component CP model by minimizing $\ell(\llbracket\boldsymbol\lambda;\mathbf B^{(1)},\ldots,\mathbf B^{(N)}\rrbracket;\mathcal D)$ over its weights and factor matrices.  Thus, the proposed rank-selection method applies to a range of tensor estimation problems in which the tensor parameter is represented by a CP decomposition. Fitting a CP model is nonconvex, and different random initializations may lead to different fitted factor structures. In practice, CP models are often fitted from multiple random initializations, and the fit with the smallest loss is retained \citep{kolda2009tensor}. We use the stability of fitted factor structures across these randomized fits to select the rank, as described in \Cref{sec:siri}.

%% file: section/section_3_method_algo_adjusted.tex
\section{Stability-Driven Tensor Rank Selection} 
\label{sec:siri}

Let \(\mathcal R\) be the set of candidate ranks. For each $r\in\mathcal R$, we fit an $r$-component CP model to the same observed data $\mathcal D$ using $T$ independent random initializations. For run $t=1,\ldots,T$, let $\widehat{\boldsymbol\lambda}_r^{(t)}$ denote the fitted weights and $\widehat{\mathbf B}_r^{(n,t)}\in\mathbb R^{I_n\times r}$ the normalized factor matrix for mode $n=1,\ldots,N$. For two runs $a$ and $b$, we define the absolute inner-product similarity matrix for mode $n$ as
\[
\mathbf C_r^{(n,a,b)}=
\left|\left(\widehat{\mathbf B}_r^{(n,a)}\right)^\top
\widehat{\mathbf B}_r^{(n,b)}\right|,
\qquad n=1,\ldots,N,
\]
where the absolute value is taken entrywise to account for the sign ambiguity.

Assessing the stability of CP components is challenging because each component involves factor vectors from all $N$ modes, which must be considered jointly. An arithmetic mean can mask a low similarity in one mode with higher similarities in the others. We therefore use the geometric mean and define the aggregated similarity matrix $\mathbf C_r^{(a,b)}\in\mathbb R^{r\times r}$ by
\[
[\mathbf C_r^{(a,b)}]_{jk}
=([\mathbf M_r^{(a,b)}]_{jk})^{1/N},
\qquad
\mathbf M_r^{(a,b)}
=\mathbf C_r^{(1,a,b)}\circledast
\mathbf C_r^{(2,a,b)}\circledast\cdots\circledast
\mathbf C_r^{(N,a,b)},
\]
where $\circledast$ denotes the Hadamard (element-wise) product. A low similarity in any mode reduces the resulting similarity between the two components. If the decomposition is stable across runs, the normalized factor vectors of matching components should be nearly collinear in each mode after an appropriate column permutation. Thus,  $\mathbf{C}_r^{(a,b)}$ tends to be close to a permutation matrix. 

The ordering of CP components may differ across runs. Let $\mathfrak S_r$ denote the set of permutations of $\{1,\ldots,r\}$. We define the similarity between two fitted decompositions as
\[
h_r^{(a,b)}
=\max_{\rho\in\mathfrak S_r}
\frac{1}{r}\sum_{j=1}^r
[\mathbf C_r^{(a,b)}]_{j,\rho(j)}.
\]
The maximization matches components one to one between the two fits, accounting for permutation ambiguity. The resulting similarity $h_r^{(a,b)}$ lies in $[0,1]$, with larger values indicating more similar factor structures. 

A natural measure of reproducibility at rank $r$ is the average pairwise similarity,
\[
\widehat{\operatorname{SIRI}}_{\mathrm{naive}}(r)
=
\frac{1}{\binom{T}{2}}
\sum_{1\le a<b\le T}h_r^{(a,b)}.
\]
Thus, $\widehat{\operatorname{SIRI}}_{\mathrm{naive}}(r) \in [0,1]$, with larger values indicating higher average similarity between fitted factor structures across random initializations. Selecting the fit with the smallest loss does not tell us whether the next run will yield a similar factor structure. Keeping only that fit also discards the information that the other runs provide about factor reproducibility. The idea behind SIRI is that changes in this reproducibility can guide rank selection. The analysis in \Cref{sub2} shows that fitted factor structures are reproducible across runs at or below the true rank and less reproducible when the fitted rank exceeds the true rank. $\widehat{\operatorname{SIRI}}_{\mathrm{naive}}(r)$ provides a starting point for measuring reproducibility at rank $r$.

However, CP model fitting is nonconvex, and some random initializations may lead to poor fits with different factor structures even when $r=R_0$. The resulting low similarities can reduce $\widehat{\operatorname{SIRI}}_{\mathrm{naive}}(r)$ and mask highly similar fits. For example, suppose runs 1, 2, and 3 produce similar good fits, while run 4 produces a poor fit with a different factor structure. Their pairwise similarities are $(0.99,0.99,0.99,0.01,0.01,0.01)$, where the first three values compare runs 1, 2, and 3 with one another, and the last three compare each of them with run 4. The same value of $\widehat{\operatorname{SIRI}}_{\mathrm{naive}}(r)=0.50$ is obtained from $(0.50,0.50,0.50,0.50,0.50,0.50)$, although only the first set contains highly similar pairs.

To distinguish highly similar pairs, we fit a two-component Gaussian mixture model using the pairwise similarities from all candidate ranks. The posterior probability that a pair belongs to the high-similarity component is
\[
p_{\mathrm H}\bigl(h_r^{(a,b)}\bigr)=
\frac{\pi\,\mathcal N\!\left(\log\{1-h_r^{(a,b)}\};\mu_{\mathrm H},\sigma_{\mathrm m}^2\right)}
{\pi\,\mathcal N\!\left(\log\{1-h_r^{(a,b)}\};\mu_{\mathrm H},\sigma_{\mathrm m}^2\right)
+(1-\pi)\,\mathcal N\!\left(\log\{1-h_r^{(a,b)}\};\mu_{\mathrm L},\sigma_{\mathrm m}^2\right)}.
\]
Here $\mu_{\mathrm H}$ and $\mu_{\mathrm L}$ are the means of the high- and low-similarity components, respectively, and $\pi$ is the mixing proportion of the high-similarity component. The notation $\mathcal N(\cdot;\mu,\sigma_{\mathrm m}^2)$ denotes the normal density with mean $\mu$ and variance $\sigma_{\mathrm m}^2$. The two Gaussian distributions have the same variance $\sigma_{\mathrm m}^2$. We use a logarithmic transformation to better distinguish similarities close to one, such as $h=0.9$ and $h=0.99$. Since applying the logarithm directly to $h$ does not effectively separate such values, we apply it to the dissimilarity $1-h$. The mixture parameters $(\pi,\mu_{\mathrm H},\mu_{\mathrm L},\sigma_{\mathrm m}^2)$ are estimated using the expectation--maximization algorithm, with computational details provided in Section S.1 of the Supplementary Material.

We define the stability index with random initializations (SIRI) as
\[
\widehat{\operatorname{SIRI}}(r)=
\left\{\frac{1}{\binom{T}{2}}\sum_{1\le a<b\le T}
p_{\mathrm H}\bigl(h_r^{(a,b)}\bigr)\right\}^{1/2},
\qquad r\in\mathcal R.
\]
SIRI measures the reproducibility of fitted factor structures across runs. It ranges from 0 to 1, with larger values indicating greater reproducibility. Because the probabilities are based on pairs of runs, we use the \(1/2\) power of their average to relate the index to individual runs.

\begin{figure}[htbp]
    \centering
    \includegraphics[
    width=0.32\textwidth,
    trim=-3bp -2bp 0bp 0bp
]{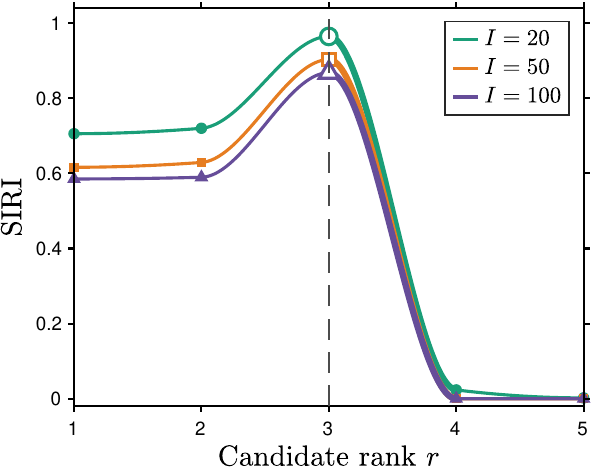}
    \hfill
    \includegraphics[width=0.32\textwidth]{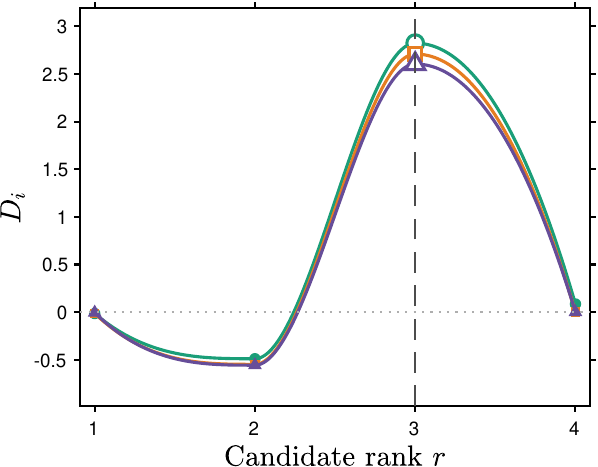}
    \hfill
    \makebox[0.32\textwidth][l]{%
    \hspace{0.15cm}%
    \raisebox{0.6cm}{%
        \includegraphics[
            width=0.32\textwidth,
            trim=25 15 30 15,
            clip
        ]{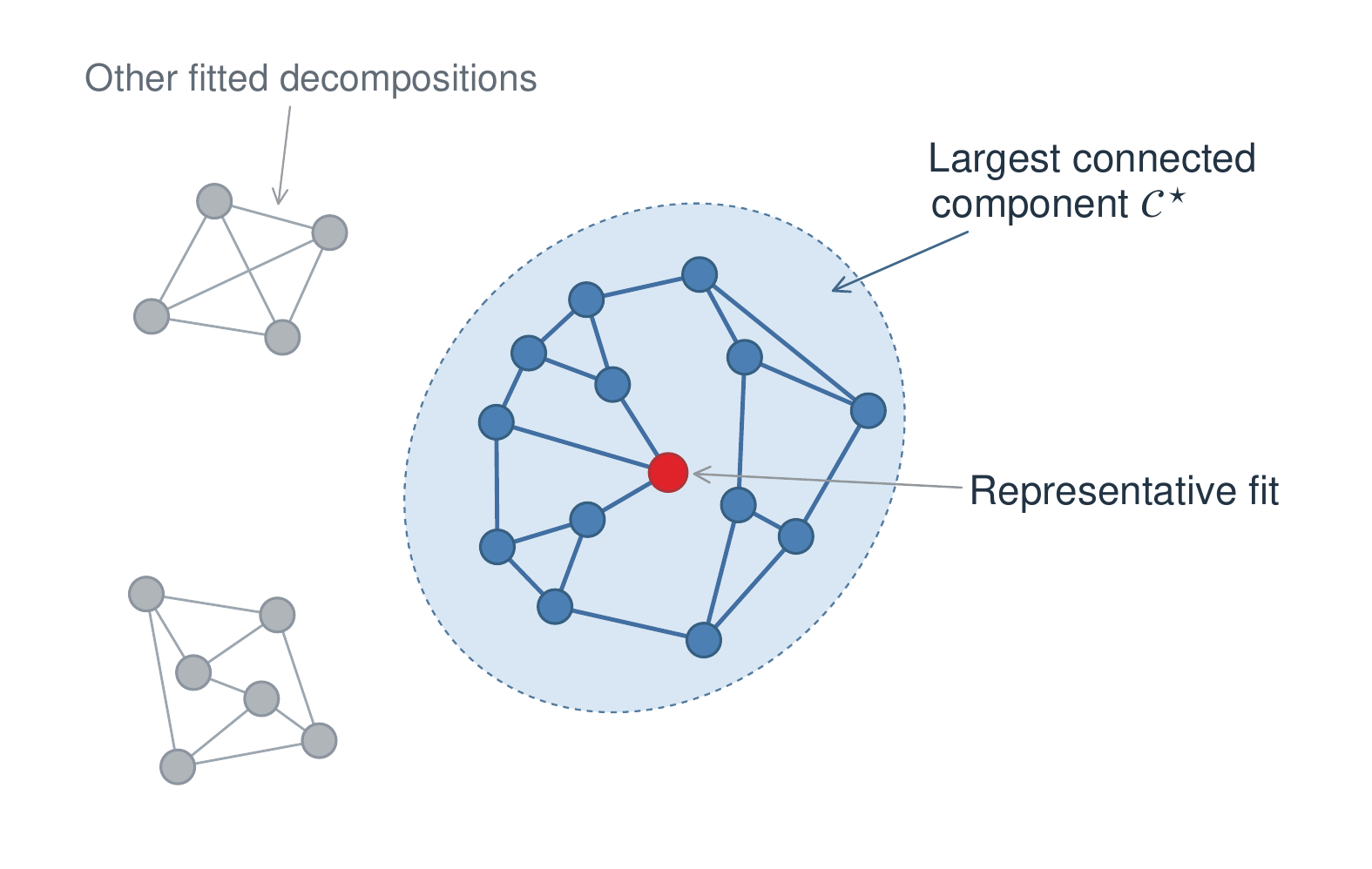}%
    }%
}

    \newlength{\figwidth}
    \setlength{\figwidth}{\linewidth}
    \caption{Illustration of SIRI rank selection and representative-fit selection. The left and middle panels show the SIRI curves and $D_i$, respectively, averaged over 100 replications for three tensor dimensions. The right panel shows the largest connected component $\mathcal C^\star$ and the representative fit selected from it.}
    \label{fig:siri}
\end{figure}

An underestimated rank can also yield reproducible fits. We therefore select the rank at which SIRI shows the largest decline as the candidate rank increases. Let $r_1<\cdots<r_K$ denote the candidate ranks. Adding the same number of components leads to a larger relative increase in complexity for a low-rank model than for a high-rank model. We therefore measure the decline in SIRI per unit relative increase in rank:
\[
D_i=\frac{\widehat{\operatorname{SIRI}}(r_i)-\widehat{\operatorname{SIRI}}(r_{i+1})}
{(r_{i+1}-r_i)/r_i},\qquad i=1,\ldots,K-1.
\]
We select $\widehat R=r_i$, where $D_i$ is the largest positive decline. To illustrate the rank-selection rule, we consider synthetic third-order tensors with generating rank $R_0=3$ and dimensions $I\times I\times I$, where $I\in\{20,50,100\}$. For each candidate rank, we obtain $T=20$ fits using the CP alternating least squares (CP-ALS) algorithm implemented in the Tensor Toolbox. The left and middle panels of Figure~\ref{fig:siri} show the SIRI curves and $D_i$, respectively, averaged over 100 replications for each tensor dimension.

Even at the selected rank $\widehat R$, repeated runs of the same fitting procedure on the same data can produce different decompositions. Rather than reporting an arbitrary run, we use the similarities across runs to select a representative fit. We connect each fit to the three other fits with the highest similarities. Fits that are directly or indirectly connected form a group. We retain the group with the most fits, called the largest connected component and denoted by $\mathcal C^\star$. Within $\mathcal C^\star$, we select the fit with the largest total similarity to the other fits as the representative fit:
\[
t^\star=\arg\max_{a\in\mathcal C^\star}
\sum_{\substack{b\in\mathcal C^\star\\b\ne a}}
h_{\widehat R}^{(a,b)}.
\]
We report the fitted decomposition from run $t^\star$. The right panel of Figure~\ref{fig:siri} illustrates this procedure, and Algorithm~\ref{alg:siri} summarizes the complete SIRI algorithm.

\begingroup
\RestyleAlgo{ruled}
\begin{algorithm}[!htbp]
\caption{Stability Index with Random Initializations (SIRI)}
\label{alg:siri}
\DontPrintSemicolon
\SetAlgoNoLine
\LinesNumbered
\SetNlSty{textnormal}{}{:}

\KwIn{Data $\mathcal D$, candidate ranks $\mathcal R=\{r_1,\ldots,r_K\}$, and number of runs $T$}
\KwOut{Selected rank $\widehat R$ and representative decomposition}

\For{$r\in\mathcal R$}{
    Obtain $T$ normalized CP fits of rank $r$ using independent random initializations\;
    \For{$1\le a<b\le T$}{
        Compute $\mathbf C_r^{(n,a,b)}\gets| (\widehat{\mathbf B}_r^{(n,a)})^\top\widehat{\mathbf B}_r^{(n,b)} |$ for $n=1,\ldots,N$\;
        Compute $\mathbf M_r^{(a,b)}\gets\mathbf C_r^{(1,a,b)}\circledast\cdots\circledast\mathbf C_r^{(N,a,b)}$\;
        Compute $[\mathbf C_r^{(a,b)}]_{jk}\gets([\mathbf M_r^{(a,b)}]_{jk})^{1/N}$\;
        Compute $h_r^{(a,b)}\gets\max_{\rho\in\mathfrak S_r}\frac1r\sum_{j=1}^{r}[\mathbf C_r^{(a,b)}]_{j,\rho(j)}$\;
    }
}
Fit the Gaussian mixture model using $\{h_r^{(a,b)}\}_{r,a<b}$\;
Compute the high-similarity probabilities $p_{\mathrm H}(h_r^{(a,b)})$\;
Compute $\widehat{\operatorname{SIRI}}(r_i)\gets\left\{\frac{1}{\binom{T}{2}}\sum_{a<b}p_{\mathrm H}(h_{r_i}^{(a,b)})\right\}^{1/2}$ for $i=1,\ldots,K$\;
Compute $D_i\gets\dfrac{\widehat{\operatorname{SIRI}}(r_i)-\widehat{\operatorname{SIRI}}(r_{i+1})}{(r_{i+1}-r_i)/r_i}$ for $i=1,\ldots,K-1$\;
Select $\widehat R=r_i$ corresponding to the largest positive $D_i$\;
Connect each fit to the three other fits with the highest similarities\;
Identify the largest connected component $\mathcal C^\star$\;
Select $t^\star\gets\arg\max_{a\in\mathcal C^\star}
\sum_{\substack{b\in\mathcal C^\star\\b\ne a}}
 h_{\widehat R}^{(a,b)}$\;
\KwRet $\widehat R$ and $(\widehat{\boldsymbol\lambda}_{\widehat R}^{(t^\star)},\widehat{\mathbf B}_{\widehat R}^{(1,t^\star)},\ldots,\widehat{\mathbf B}_{\widehat R}^{(N,t^\star)})$\;
\end{algorithm}
\endgroup

\begin{remark}[Algorithmic Flexibility and Parallel Computation]
SIRI can be used with different CP solvers, as illustrated in Section S.4.2 of the Supplementary Material. It also applies to a range of tensor problems based on CP factor estimation, including tensor completion, tensor clustering, and tensor regression. Fits at different candidate ranks and from different random initializations can be computed in parallel, which can reduce the wall-clock time required for repeated fitting. The SIRI MATLAB package will be released upon acceptance.
\end{remark}

%% file: section/section_4_theory.tex
\section{Theoretical Properties}
\label{sec:theory}
We first study how reliably a finite number of runs can determine the rank selected by SIRI on a fixed data set. We then study when the decline in factor reproducibility identifies the true rank under a Gaussian tensor denoising model. Proofs are given in the Supplementary Material.

\subsection{Finite-run reliability on fixed data}
\label{sub1}
On a fixed data set, SIRI estimates factor reproducibility at each candidate rank from a finite number of fits. A different set of random initializations can change these estimates and hence the selected rank. To isolate the effect of using finitely many runs, we hold the observed data $\mathcal D$, the fitting procedure, and the candidate ranks $\mathcal R$ fixed. We compare the rank selected from finitely many runs with the rank that the same rule would select if the distributions of pairwise similarities were known. At each candidate rank, the fits are conditionally independent and identically distributed across runs given $\mathcal D$. For each $r\in\mathcal R$, let $F_r$ denote the conditional distribution of $\log(1-h_r^{(a,b)})$ given $\mathcal D$ for two independent fits at rank $r$. Applying the population version of the Gaussian mixture fitting procedure to these distributions gives a high-similarity probability function $p_{\mathrm H}^{\circ}$. The corresponding population SIRI value is $\operatorname{SIRI}(r)=\left[\mathbb E\{p_{\mathrm H}^{\circ}(h_r^{(a,b)})\mid\mathcal D\}\right]^{1/2}$. Applying the rank-selection rule to the population SIRI values gives the population target rank \(R^{\circ}\). The true rank $R_0$ is a property of the signal tensor, and the two ranks need not be equal.

\begin{assumption}\label{ass:finite-run-calibration}
Each $F_r$ has an exponentially decaying left tail. When the log-dissimilarity distributions converge to the $F_r$ in distribution and in second moments, all resulting SIRI vectors approach the set of population SIRI vectors. All population outputs select the same rank $R^\circ<\max\mathcal R$, whose standardized decline exceeds zero and all competing declines by a uniform positive margin.
\end{assumption}

Assumption~\ref{ass:finite-run-calibration} controls the tail of the log dissimilarities and the stability of the SIRI values. The positive margin ensures that small changes in the standardized declines preserve the choice of $R^\circ$. Let $c_T>0$ be a deterministic quantity determined by the population distributions and the SIRI procedure. A larger $c_T$ leads to a smaller error bound in Theorem~\ref{thm:finite-run}. The construction of \(c_T\) is given in the proof of Theorem~\ref{thm:finite-run}. The following result gives an upper bound on the probability that $\widehat R$ differs from the population target $R^\circ$.

\begin{theorem}\label{thm:finite-run}
Suppose Assumption~\ref{ass:finite-run-calibration} holds, $T\ge3$, and $F_r$ is continuous for at least one $r\in\mathcal R$. Then
\[
\Pr(\widehat R\ne R^\circ\mid\mathcal D)
\le \left\{1+\frac{e^2}{4}+(2eK)^{1/8}\right\}
\exp\!\left[-\min\left\{
\frac{\lfloor T/2\rfloor c_T^2}{4},\,
\lfloor T/2\rfloor^{2/3}c_T^{2/3}
\right\}\right],
\]
where $e$ denotes the base of the natural logarithm.
\end{theorem}

Theorem~\ref{thm:finite-run} bounds the probability that random initializations lead SIRI to select a rank other than $R^\circ$ on the observed data. For a given $c_T$, the bound decreases as $\lfloor T/2\rfloor$ increases. The number of candidate ranks affects the leading factor and may also affect $c_T$. The bound involves \(\lfloor T/2\rfloor\) rather than the number of pairs \(T(T-1)/2\) because pairs sharing a fit are dependent. If the fitting procedure and the population target $R^\circ$ are fixed, and $c_T$ remains above a positive constant for sufficiently large $T$, then $\Pr(\widehat R\ne R^\circ\mid\mathcal D)\to0$ as $T\to\infty$.

\subsection{Consistent recovery of the true CP rank}
\label{sub2}
We now study whether SIRI can recover the true CP rank $R_0$ under a Gaussian tensor denoising model. Let $\mathcal Y=\mathcal X^\star+\sigma\mathcal E$, where $\mathcal X^\star\in\mathbb R^{I\times I\times I}$ has CP rank $R_0$, $\sigma>0$, and the entries of $\mathcal E$ are independent standard Gaussian variables. The candidate ranks are $\mathcal R=\{1,\ldots,K\}$, where $R_0$ and $K$ are fixed. At each candidate rank, we obtain $T$ fits using the randomized spectral initialization and one complete sequential CP alternating least squares (CP-ALS) sweep specified in the Supplementary Material. The analysis uses the following assumptions.

\begin{assumption}\label{cond:factor-structure}
The factor matrices satisfy $(\mathbf B^{(n)})^\top\mathbf B^{(n)}=\mathbf I_{R_0}$ for $n=1,2,3$.
\end{assumption}

\begin{assumption}\label{cond:signal-light}
The component weights satisfy $\lambda_j=w_j\sigma I^{3/4}a_I$ for $j=1,\ldots,R_0$, where $w_1>\cdots>w_{R_0}>0$ are fixed constants and $a_I$ is a positive sequence tending to infinity.
\end{assumption}

Assumption~\ref{cond:factor-structure} specifies an orthogonally decomposable signal model, as considered in \citet{hu2025convergence}. Orthogonality simplifies the analysis of spectral initialization and CP-ALS updates. With nonorthogonal factors, the spectral initialization used here may fail to recover the true factors even without noise. Rank-selection analysis would then need to account for this initialization error. Assumption~\ref{cond:signal-light} requires the component weights to be distinct and to grow at a common rate faster than $\sigma I^{3/4}$. A comparable signal scale arises in spectral initialization for tensor denoising \citep{zhang2018tensor}. The distinct weights are used to analyze the spectral initialization through eigenvector perturbation bounds \citep{yu2015useful} and to distinguish the log dissimilarities at candidate ranks up to $R_0$.

\begin{theorem}\label{thm:rank}
Suppose Assumptions~\ref{cond:factor-structure} and~\ref{cond:signal-light} hold. Let $R_0\ge2$ and $K-R_0\ge2$, and let the initialization scale $c_{\mathrm{init}}$ satisfy
\(
c_{\mathrm{init}} > 12\left\{\left(\frac{(K-R_0)(R_0+1)}{R_0(K-R_0-1)}\right)^3-1\right\}^{1/2}.
\)
For any $0<\alpha<1/4$, $0<\varepsilon<1$, and $M>0$, there is a constant $c_{\mathrm{err}}>0$ such that, for all sufficiently large $I$ and $3\le T\le I^M$,
\[
\Pr(\widehat R\ne R_0)
\le (1+3I^{-\alpha/2}+\varepsilon)\exp(-I^\alpha)
+\exp\!\left\{-(1-\varepsilon)c_{\mathrm{err}}\lfloor T/2\rfloor I^\alpha\right\},
\]
where $c_{\mathrm{err}}$ is determined by $R_0$, $K$, $c_{\mathrm{init}}$, and the relative component weights. Consequently, for fixed $T\ge3$, $\Pr(\widehat R=R_0)\to1$ as $I\to\infty$.
\end{theorem}

Theorem~\ref{thm:rank} establishes rank-selection consistency as the tensor dimension increases, even for a fixed number of runs $T\ge3$. The first term primarily reflects variation in the observed tensor and decreases with $I$. Under the stated signal condition, the signal components become increasingly distinguishable from noise as $I$ grows. The simulations in \Cref{sec:simulations} show the same trend under heavy-tailed noise, with rank-selection accuracy improving as the tensor dimension increases. The second term reflects variation across randomized fits. Its exponent grows at the rate $I^\alpha\lfloor T/2\rfloor$, so increasing the number of runs improves this part of the bound. The constant $c_{\mathrm{err}}$ reflects the amount of variation that the mixture grouping and rank-selection rule can tolerate.

The proof of Theorem~\ref{thm:rank} also shows how changes in factor reproducibility lead to the selection of the true rank. All asymptotic statements below are understood as $I\to\infty$ under the conditions of the theorem. For two runs $a$ and $b$ with independent random initializations, the following statements hold simultaneously with probability tending to one. For $r\le R_0$,
\[
1-h_r^{(a,b)}=\frac{2c_{\mathrm{init}}^2}{3rIa_I^4}
\sum_{j=1}^r w_j^{-4}\{1+o(1)\}.
\]
Thus, the pairwise dissimilarity tends to zero in probability at every rank up to $R_0$. In particular, an underestimated model can yield reproducible fits because repeated runs recover the same leading signal components. The factor $(Ia_I^4)^{-1}$ describes the rate of this convergence, while $r^{-1}\sum_{j=1}^r w_j^{-4}$ reflects the contribution of the included components. Since $w_1>\cdots>w_{R_0}$, this average increases with $r$. For $r>R_0$, the corresponding pairwise similarity satisfies
\[
\frac{R_0}{r}-o(1)\le h_r^{(a,b)}
\le\frac{R_0}{r}+\frac{r-R_0}{r}
\left(\frac{144}{144+c_{\mathrm{init}}^2}\right)^{1/3}+o(1).
\]
The first term in the upper bound reflects the $R_0$ signal components, whereas the second accounts for the $r-R_0$ additional components. Because $(144/(144+c_{\mathrm{init}}^2))^{1/3}<1$, the limiting upper bound is strictly below one for each fixed $r>R_0$. Hence, the additional components reduce the reproducibility of an overfitted decomposition. These statements imply that $\log(1-h_r^{(a,b)})\to-\infty$ in probability for $r\le R_0$, whereas $\log(1-h_r^{(a,b)})$ remains bounded in probability for $r>R_0$. 

The Gaussian mixture model uses these log dissimilarities to determine the high-similarity probabilities and the resulting SIRI values. The proof further shows that, with probability tending to one, the standardized decline in SIRI from $R_0$ to $R_0+1$ is positive and exceeds all competing declines. On this event, the rank-selection rule selects $\widehat R=R_0$.

%% file: section/section_5_numerical.tex
\section{Numerical Experiments}
\label{sec:exp}

\subsection{Simulations}
\label{sec:simulations}
We first compare SIRI with benchmark methods across different tensor dimensions, generating ranks, noise distributions, noise levels, and factor structures. In the baseline settings, we generate a third-order tensor $\mathcal X^\star=\sum_{j=1}^{R_0}\lambda_j\widetilde{\mathbf b}_j^{(1)}\circ\widetilde{\mathbf b}_j^{(2)}\circ\widetilde{\mathbf b}_j^{(3)}\in\mathbb R^{I\times I\times I}$, where the entries of $\widetilde{\mathbf b}_j^{(n)}$ are generated independently from the standard Gaussian distribution. We set $\lambda_j=1$ for $j=1,\ldots,R_0$. The observed tensor is $\mathcal Y=\mathcal X^\star+\sigma\mathcal E$, where $\mathcal E$ is the noise tensor and $\sigma$ controls the noise level. We consider generating ranks $R_0\in\{3,7\}$, with candidate ranks $\{1,\ldots,5\}$ and $\{1,\ldots,10\}$, respectively.

We consider three groups of settings. First, for \(I\in\{50,100\}\) and both generating ranks, we use Gaussian, Student-\(t_3\), and uniform noise on \((-0.5,0.5)\) at \(\sigma\in\{0.5,1,3\}\). Second, for \(I=100\) and both generating ranks, we consider Laplace noise with location 0 and scale 1, exponential noise with rate 1, and contaminated Gaussian noise at \(\sigma\in\{1,3\}\). For contaminated Gaussian noise, each entry is drawn from a standard Gaussian distribution with probability \(0.95\) and from a Gaussian distribution with mean 0 and standard deviation 5 with probability \(0.05\). The non-Gaussian noise tensors are rescaled to unit sample standard deviation before multiplication by \(\sigma\). Third, we examine factor sparsity, factor leverage, and observation contamination under Gaussian noise, with \(I=100\) and \(\sigma=1\), for both generating ranks. We introduce factor sparsity by setting either \(40\%\) or \(80\%\) of the factor entries to zero. For factor leverage, we set one randomly selected entry in each factor matrix to 10. For observation contamination, we add independent Gaussian errors with standard deviation \(5\sigma\) to \(5\%\) of the observed entries.

We compare SIRI with AIC, BIC, the core consistency diagnostic (CCD) \citep{bro2003new}, and automatic relevance determination (ARD) \citep{morup2009automatic}. For each candidate rank $r$, we compute $\operatorname{AIC}(r)=n_{\mathrm{obs}}\log(\operatorname{RSS}_r/n_{\mathrm{obs}})+2p_r$ and $\operatorname{BIC}(r)=n_{\mathrm{obs}}\log(\operatorname{RSS}_r/n_{\mathrm{obs}})+p_r\log n_{\mathrm{obs}}$, where $\operatorname{RSS}_r$ is the residual sum of squares of the fitted tensor, $n_{\mathrm{obs}}=\prod_{j=1}^N I_j$, and $p_r=r(\sum_{j=1}^N I_j-N+1)$. Each criterion selects the candidate rank with the smallest value. Throughout this section, all methods use the same observed data within each replication. SIRI uses $T=20$ CP-ALS fits at each candidate rank with independent Gaussian random initializations. Each fit uses at most 100 sweeps and a convergence tolerance of $10^{-5}$. ARD uses its Bayesian fitting procedure. Each setting has 100 independent replications. We report the proportion of replications selecting the generating rank $R_0$.

\begin{table}[htbp]
\centering
\begingroup
\renewcommand{\baselinestretch}{1}
\normalsize
\setlength{\tabcolsep}{2pt}
\renewcommand{\arraystretch}{1.05}
\begin{threeparttable}
\caption{Recovery of the generating rank in CP decomposition.}
\label{tab:exp1}
\begin{tabular}{@{}llc*{5}{r}@{\hspace{6pt}}*{5}{r}@{}}
\toprule
\multirow{2}{*}{$I$} & \multirow{2}{*}{Setting} &
\multirow{2}{*}{$\sigma$} & \multicolumn{5}{c}{$R_0=3$} &
\multicolumn{5}{c}{$R_0=7$} \\
\cmidrule(lr){4-8}\cmidrule(l){9-13}
& & & AIC & BIC & CCD & ARD & SIRI & AIC & BIC & CCD & ARD & SIRI \\
\midrule
\multirow{9}{*}{50} & Gaussian & 0.5 & 0.91 & 0.92 & 0.87 & 0.96 & \textbf{1.00} & 0.65 & 0.65 & 0.70 & 0.95 & \textbf{1.00} \\
 & Gaussian & 1 & 0.79 & 0.88 & 0.75 & \textbf{1.00} & \textbf{1.00} & 0.60 & 0.64 & 0.63 & 0.99 & \textbf{1.00} \\
 & Gaussian & 3 & 0.14 & 0.90 & 0.08 & 0.47 & \textbf{1.00} & 0.26 & 0.71 & 0.43 & 0.88 & \textbf{1.00} \\
 & Student-$t_3$ & 0.5 & 0.79 & 0.87 & 0.85 & 0.79 & \textbf{1.00} & 0.58 & 0.63 & 0.63 & 0.93 & \textbf{0.99} \\
 & Student-$t_3$ & 1 & 0.46 & 0.78 & 0.76 & 0.29 & \textbf{0.97} & 0.36 & 0.59 & 0.58 & 0.74 & \textbf{0.99} \\
 & Student-$t_3$ & 3 & 0.01 & 0.50 & 0.06 & 0.00 & \textbf{0.63} & 0.01 & 0.43 & 0.12 & 0.00 & \textbf{0.72} \\
 & Uniform & 0.5 & 0.91 & 0.91 & 0.91 & 0.96 & \textbf{1.00} & 0.62 & 0.62 & 0.65 & 0.96 & \textbf{1.00} \\
 & Uniform & 1 & 0.77 & 0.92 & 0.78 & 0.99 & \textbf{1.00} & 0.63 & 0.64 & 0.70 & \textbf{1.00} & \textbf{1.00} \\
 & Uniform & 3 & 0.21 & 0.91 & 0.12 & 0.44 & \textbf{1.00} & 0.17 & 0.74 & 0.47 & 0.93 & \textbf{1.00} \\
\midrule
\multirow{19}{*}{100} & Gaussian & 0.5 & 0.86 & 0.86 & 0.87 & 0.74 & \textbf{1.00} & 0.64 & 0.64 & 0.53 & 0.31 & \textbf{1.00} \\
 & Gaussian & 1 & 0.92 & 0.92 & 0.82 & 0.91 & \textbf{1.00} & 0.62 & 0.62 & 0.62 & 0.56 & \textbf{1.00} \\
 & Gaussian & 3 & 0.65 & 0.89 & 0.42 & 0.24 & \textbf{1.00} & 0.64 & 0.69 & 0.51 & 0.87 & \textbf{1.00} \\
 & Student-$t_3$ & 0.5 & 0.83 & 0.84 & 0.85 & 0.72 & \textbf{1.00} & 0.62 & 0.63 & 0.59 & 0.37 & \textbf{1.00} \\
 & Student-$t_3$ & 1 & 0.75 & 0.82 & 0.78 & 0.52 & \textbf{0.99} & 0.49 & 0.52 & 0.56 & 0.60 & \textbf{1.00} \\
 & Student-$t_3$ & 3 & 0.17 & 0.49 & 0.29 & 0.00 & \textbf{0.77} & 0.22 & 0.45 & 0.43 & 0.02 & \textbf{0.90} \\
 & Uniform & 0.5 & 0.84 & 0.84 & 0.83 & 0.77 & \textbf{1.00} & 0.64 & 0.64 & 0.53 & 0.34 & \textbf{1.00} \\
 & Uniform & 1 & 0.87 & 0.87 & 0.83 & 0.93 & \textbf{1.00} & 0.62 & 0.62 & 0.59 & 0.69 & \textbf{1.00} \\
 & Uniform & 3 & 0.65 & 0.94 & 0.44 & 0.18 & \textbf{1.00} & 0.48 & 0.55 & 0.57 & 0.90 & \textbf{0.99} \\
 & Laplace & 1 & 0.85 & 0.85 & 0.81 & 0.90 & \textbf{1.00} & 0.59 & 0.59 & 0.59 & 0.72 & \textbf{1.00} \\
 & Laplace & 3 & 0.61 & 0.92 & 0.38 & 0.20 & \textbf{1.00} & 0.58 & 0.62 & 0.57 & 0.89 & \textbf{1.00} \\
 & Skewed exponential & 1 & 0.91 & 0.92 & 0.82 & 0.90 & \textbf{1.00} & 0.65 & 0.65 & 0.63 & 0.64 & \textbf{1.00} \\
 & Skewed exponential & 3 & 0.62 & 0.94 & 0.34 & 0.26 & \textbf{1.00} & 0.65 & 0.70 & 0.49 & 0.89 & \textbf{1.00} \\
 & Contaminated Gaussian & 1 & 0.91 & 0.92 & 0.78 & 0.94 & \textbf{1.00} & 0.66 & 0.66 & 0.59 & 0.69 & \textbf{1.00} \\
 & Contaminated Gaussian & 3 & 0.57 & 0.93 & 0.44 & 0.43 & \textbf{1.00} & 0.62 & 0.64 & 0.56 & 0.90 & \textbf{1.00} \\
 & Sparsity (40\%) & 1 & 0.71 & 0.84 & 0.70 & 0.83 & \textbf{1.00} & 0.54 & 0.55 & 0.55 & 0.83 & \textbf{0.99} \\
 & Sparsity (80\%) & 1 & 0.04 & 0.37 & 0.00 & 0.00 & \textbf{0.76} & 0.02 & 0.17 & 0.01 & 0.00 & \textbf{0.54} \\
 & Factor leverage & 1 & 0.84 & 0.84 & 0.78 & 0.84 & \textbf{1.00} & 0.40 & 0.40 & 0.47 & 0.67 & \textbf{0.97} \\
 & \begin{tabular}[c]{@{}l@{}}Observation contamination \end{tabular} & 1 & 0.89 & 0.93 & 0.79 & 0.94 & \textbf{1.00} & 0.63 & 0.63 & 0.54 & 0.86 & \textbf{1.00} \\
\bottomrule
\end{tabular}
\begin{tablenotes}[flushleft]
\renewcommand{\baselinestretch}{1}
\normalsize
\item[] \textit{Notes:} Entries are proportions of 100 independent replications
in which the selected rank equals $R_0$. The highest values for each setting and
generating rank are shown in bold.
\end{tablenotes}
\end{threeparttable}
\endgroup
\end{table}

In Table~\ref{tab:exp1}, SIRI attains the highest proportion of correct rank selections in every setting, with values between 0.99 and 1.00 in most cases. Recovery decreases under Student-\(t_3\) noise at \(\sigma=3\) and under \(80\%\) factor sparsity, with a larger decrease under severe sparsity for \(R_0=7\), but SIRI still outperforms the other methods. Large noise realizations may make components harder to distinguish, and highly sparse factors may make CP-ALS more sensitive to initialization. AIC and CCD generally have lower recovery proportions at higher noise levels. BIC is relatively stable under Gaussian and uniform noise, but its recovery decreases under heavy-tailed noise and severe sparsity. ARD performs well in some settings but has low recovery under Student-\(t_3\) noise at \(\sigma=3\) and under severe sparsity. Section S.4 of the Supplementary Material reports sensitivity to \(T\), results for alternative solvers, and experiments on fourth- and fifth-order tensors.

We next evaluate SIRI in tensor regression with Gaussian, Poisson, and Bernoulli responses. For each replication, we generate the factor matrices of the coefficient tensor \(\mathcal X^\star\) with independent standard Gaussian entries. We use tensors of dimension \(10\times10\times10\) in the dense settings and \(20\times20\times20\) in the sparse settings. In the sparse settings, each factor entry is independently set to zero with probability \(0.5\). For each observation \(i\), we generate a tensor predictor \(\mathcal T_i\) with independent \(\mathcal N(0,c^2)\) entries and define \(\eta_i=\langle\mathcal X^\star,\mathcal T_i\rangle\). Conditional on the coefficient tensor and predictors, the responses are generated independently. For Gaussian responses, we set \(c=1\) and generate \(y_i\sim\mathcal N(\eta_i,\tau^2s_\eta^2)\). Here \(s_\eta\) is the sample standard deviation of the linear predictors, and \(\tau\) specifies the noise level. For Poisson responses, we use \(c=0.01\) and generate \(y_i\sim\operatorname{Poisson}(e^{\eta_i})\). For Bernoulli responses, we use \(c=0.1\) and generate \(y_i\sim\operatorname{Bernoulli}((1+e^{-\eta_i})^{-1})\). We consider generating ranks \(R_0\in\{3,5\}\), with candidate ranks \(\{1,\ldots,5\}\) and \(\{1,\ldots,8\}\), respectively. For dense Gaussian regression, we vary \(n\in\{250,500,1000\}\) at \(\tau=0.05\) and \(\tau\in\{0.01,0.05,0.10\}\) at \(n=500\). For sparse Gaussian regression, we vary \(n\in\{1000,2000\}\) at \(\tau=0.05\) and use the same three noise levels at \(n=1000\). For Poisson and Bernoulli regression, we use \(n\in\{1000,2000,3000\}\) in the dense settings and \(n\in\{2000,3000,4000\}\) in the sparse settings.

We compare SIRI with AIC, BIC, and cross-validation (CV). The regression models are fitted using the Tensor Regression Toolbox \citep{zhou2013tensor}. For each candidate rank $r$, we compute $\operatorname{AIC}(r)=\operatorname{Dev}_r+2p_r$ and $\operatorname{BIC}(r)=\operatorname{Dev}_r+p_r\log n$, where $p_r$ denotes the number of model parameters and $\operatorname{Dev}_r$ is the residual sum of squares for Gaussian responses and the binomial or Poisson deviance for Bernoulli or Poisson responses, respectively. Each criterion selects the candidate rank with the smallest value. In the sparse settings, we use regularized tensor regression, with the regularization parameter selected at each candidate rank by five-fold CV. The CV benchmark selects the rank using the mean squared prediction error of the fitted conditional mean. Each setting has 100 independent replications, and we report the proportion of replications in which the selected rank equals $R_0$.

\begin{table}[htbp]
\centering
\begingroup
\renewcommand{\baselinestretch}{1}
\normalsize
\setlength{\tabcolsep}{5pt}
\renewcommand{\arraystretch}{1.05}
\begin{threeparttable}
\caption{Recovery of the generating rank in tensor regression.}
\label{tab:regression}
\begin{tabular*}{\linewidth}{@{\extracolsep{\fill}}lrc*{4}{r}@{\hspace{12pt}}*{4}{r}@{}}
\toprule
\multirow{2}{*}{Response} &
\multirow{2}{*}{$n$} &
\multirow{2}{*}{$\tau$} &
\multicolumn{4}{c}{$R_0=3$} &
\multicolumn{4}{c}{$R_0=5$} \\
\cmidrule(lr){4-7}\cmidrule(l){8-11}
& & & AIC & BIC & CV & SIRI & AIC & BIC & CV & SIRI \\
\midrule
\multicolumn{11}{@{}l@{}}{\textit{Dense coefficients} ($10\times10\times10$)}\\
\multirow{5}{*}{Gaussian}
& 250  & 0.05 & 0.00 & 0.04 & 0.97 & \textbf{1.00} & 0.27 & 0.31 & 0.00 & \textbf{0.60} \\
& 500  & 0.01 & \textbf{1.00} & \textbf{1.00} & \textbf{1.00} & \textbf{1.00} & 0.99 & \textbf{1.00} & \textbf{1.00} & \textbf{1.00} \\
& 500  & 0.05 & 0.00 & 0.03 & \textbf{1.00} & \textbf{1.00} & 0.00 & 0.00 & 0.99 & \textbf{1.00} \\
& 500  & 0.10 & 0.00 & 0.00 & \textbf{1.00} & \textbf{1.00} & 0.00 & 0.00 & \textbf{1.00} & \textbf{1.00} \\
& 1000 & 0.05 & 0.00 & 0.08 & 0.99 & \textbf{1.00} & 0.00 & 0.00 & \textbf{1.00} & 0.98 \\
\multirow{3}{*}{Poisson}
& 1000 & -- & 0.06 & 0.00 & 0.07 & \textbf{0.33} & 0.08 & 0.00 & 0.00 & \textbf{0.27} \\
& 2000 & -- & 0.07 & 0.08 & 0.48 & \textbf{0.65} & 0.09 & 0.01 & 0.24 & \textbf{0.47} \\
& 3000 & -- & 0.05 & 0.22 & 0.75 & \textbf{0.78} & 0.04 & 0.08 & 0.51 & \textbf{0.66} \\
\multirow{3}{*}{Bernoulli}
& 1000 & -- & 0.00 & 0.75 & 0.84 & \textbf{0.90} & 0.30 & 0.44 & 0.10 & \textbf{0.46} \\
& 2000 & -- & 0.00 & 0.94 & \textbf{0.99} & 0.96 & 0.00 & 0.75 & 0.86 & \textbf{0.96} \\
& 3000 & -- & 0.00 & \textbf{1.00} & \textbf{1.00} & \textbf{1.00} & 0.00 & 0.88 & 0.98 & \textbf{0.99} \\
\midrule
\multicolumn{11}{@{}l@{}}{\textit{Sparse coefficients} ($20\times20\times20$, 50\% factor sparsity)}\\
\multirow{4}{*}{Gaussian}
& 1000 & 0.01 & 0.97 & 0.97 & 0.87 & \textbf{1.00} & 0.99 & \textbf{1.00} & 0.58 & 0.99 \\
& 1000 & 0.05 & 0.00 & 0.07 & 0.88 & \textbf{1.00} & 0.00 & 0.01 & 0.51 & \textbf{0.98} \\
& 1000 & 0.10 & 0.00 & 0.00 & 0.85 & \textbf{1.00} & 0.00 & 0.00 & 0.59 & \textbf{0.98} \\
& 2000 & 0.05 & 0.00 & 0.13 & \textbf{0.99} & \textbf{0.99} & 0.00 & 0.01 & 0.90 & \textbf{1.00} \\
\multirow{3}{*}{Poisson}
& 2000 & -- & 0.02 & 0.03 & 0.07 & \textbf{0.19} & \textbf{0.09} & 0.00 & 0.01 & 0.07 \\
& 3000 & -- & 0.01 & 0.05 & 0.30 & \textbf{0.34} & 0.05 & 0.00 & 0.08 & \textbf{0.18} \\
& 4000 & -- & 0.06 & 0.10 & 0.34 & \textbf{0.41} & 0.02 & 0.02 & 0.22 & \textbf{0.30} \\
\multirow{3}{*}{Bernoulli}
& 2000 & -- & 0.00 & 0.59 & 0.71 & \textbf{0.76} & 0.31 & 0.32 & 0.04 & \textbf{0.39} \\
& 3000 & -- & 0.00 & 0.69 & 0.84 & \textbf{0.88} & 0.00 & 0.51 & 0.38 & \textbf{0.70} \\
& 4000 & -- & 0.00 & 0.73 & 0.90 & \textbf{0.91} & 0.00 & 0.51 & 0.70 & \textbf{0.74} \\
\bottomrule
\end{tabular*}
\begin{tablenotes}[flushleft]
\renewcommand{\baselinestretch}{1}
\normalsize
\item[] \textit{Notes:} Entries are proportions of 100 independent replications in which the selected rank equals $R_0$. The noise level $\tau$ applies only to Gaussian responses. The highest values for each setting and generating rank are shown in bold.
\end{tablenotes}
\end{threeparttable}
\endgroup
\end{table}

Table~\ref{tab:regression} shows that SIRI achieves high recovery proportions in most Gaussian regression settings, although recovery is lower for dense rank-five regression at $n=250$. CV also performs well in dense Gaussian regression, but its recovery is lower in several sparse settings. AIC and BIC perform well at the lowest Gaussian noise level, whereas their recovery proportions are low in most settings with higher noise levels. For Poisson responses, SIRI has the highest recovery proportion in all but one setting, and its recovery improves with sample size. In the sparse regression setting with $R_0=5$ and $n=2000$, its recovery proportion is 0.07, compared with 0.09 for AIC. Sparse Poisson regression remains difficult for all methods. Estimating the higher dimensional coefficient tensor from count responses may make rank selection more difficult. For Bernoulli responses, SIRI generally performs well and has higher recovery proportions than the comparison methods in all sparse settings. In dense settings, CV and BIC also perform well as the sample size increases. These results support the use of SIRI for rank selection in tensor regression.

\subsection{Application to EEM Fluorescence Spectroscopy}
We apply SIRI to two excitation--emission matrix (EEM) data sets from fluorescence spectroscopy. Low-rank tensor decompositions are commonly used to identify the fluorescent components in these data. The Chemical Mixture data (\url{https://gitlab.com/tensors/tensor_data_eem}) contain 18 samples prepared from Val--Tyr--Val, Trp--Gly, and phenylalanine, measured at 251 emission and 21 excitation wavelengths, giving a tensor of size $18\times251\times21$ \citep{ballard2025tensor}. The Amino Acids data (\url{https://ucphchemometrics.com/2023/05/04/amino-acids-fluorescence-data/}) contain 5 samples with varying concentrations of tyrosine, tryptophan, and phenylalanine, measured at 51 excitation and 201 emission wavelengths, giving a tensor of size $5\times51\times201$. The three known fluorescent compounds in each data set provide the reference rank $R_{\mathrm{ref}}=3$.

\begin{figure}[htbp]
    \centering
    \includegraphics[width=\textwidth]{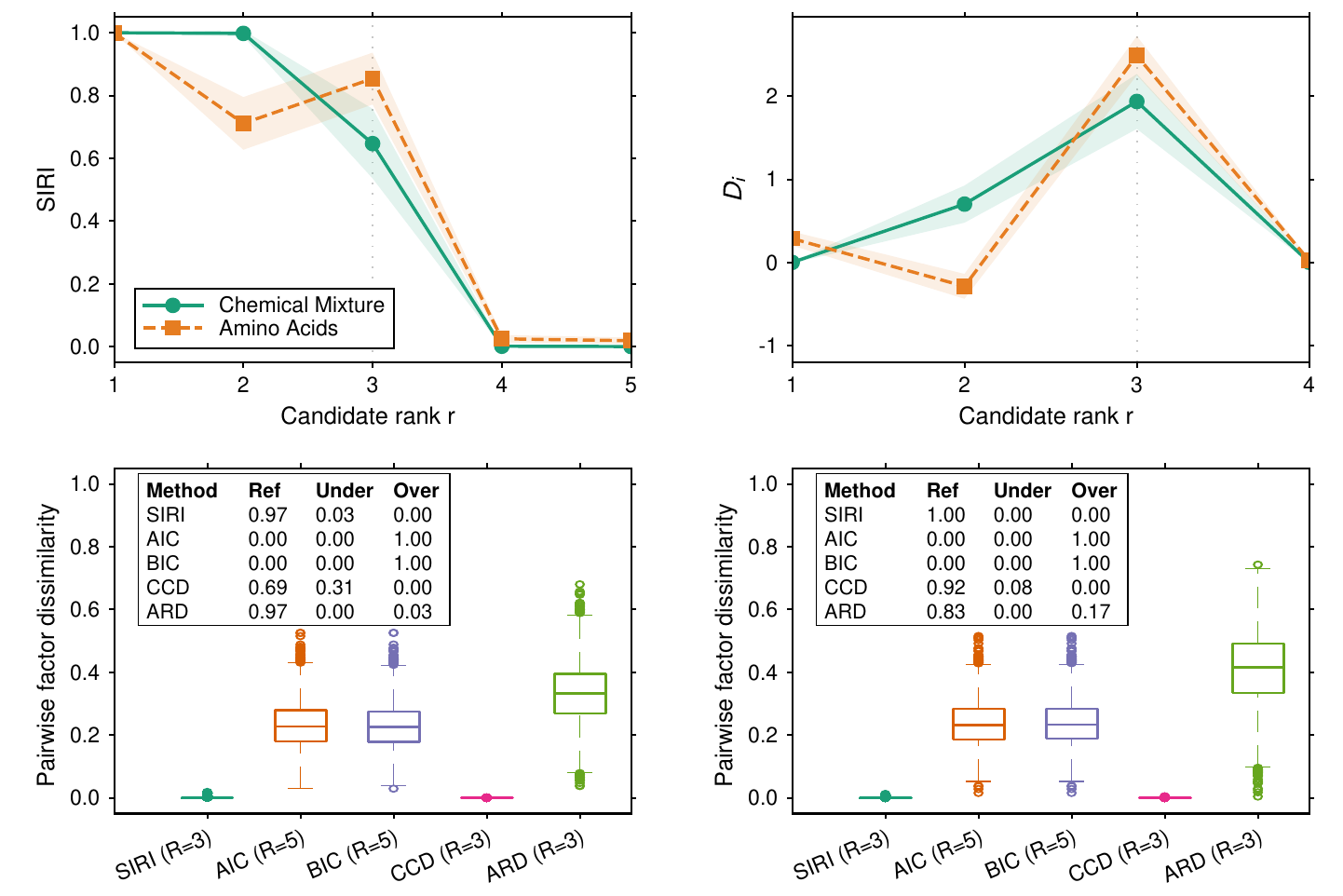}
    \caption{Rank selection and factor reproducibility for the two EEM data sets across 100 repetitions. Top left and right: mean SIRI and $D_i$ curves, respectively, with shaded bands showing one standard deviation. Bottom left and right: pairwise factor dissimilarities across repetitions for Chemical Mixture and Amino Acids, respectively. The boxplots use repetitions selecting each method's most frequently selected rank, indicated in parentheses. Inset tables report the proportions of repetitions selecting the reference rank of three (Ref), a lower rank (Under), or a higher rank (Over).}
    \label{fig:td}
\end{figure}

We use candidate ranks $\mathcal R=\{1,\ldots,5\}$ and repeat the complete fitting and rank-selection procedure 100 times on each data set using independent random seeds. For each method, we record the selected rank and corresponding fitted decomposition in each repetition. To compare the fitted factors across repetitions, we compute pairwise factor dissimilarities among decompositions at each method's most frequently selected rank. We also average the SIRI and $D_i$ curves across the 100 repetitions. The results are shown in Figure~\ref{fig:td}. The mean SIRI curves show a marked decrease between ranks three and four in both data sets, and the mean $D_i$ curves attain their maxima at rank three. SIRI selects the reference rank in 97 of the 100 repetitions for Chemical Mixture and all 100 repetitions for Amino Acids. The boxplots also show that its factor estimates are highly reproducible across repetitions. AIC and BIC select ranks above the reference rank in every repetition. CCD produces reproducible factor estimates but tends to underestimate the rank, particularly for Chemical Mixture. ARD selects rank three as often as SIRI for Chemical Mixture but less frequently for Amino Acids. Its fitted factors have larger pairwise dissimilarities. Thus, SIRI provides both reliable selection of the reference rank and reproducible factor estimates.

\begin{figure}[htbp]
    \centering
    \begin{minipage}{0.48\textwidth}
        \centering
        \includegraphics[width=\linewidth]{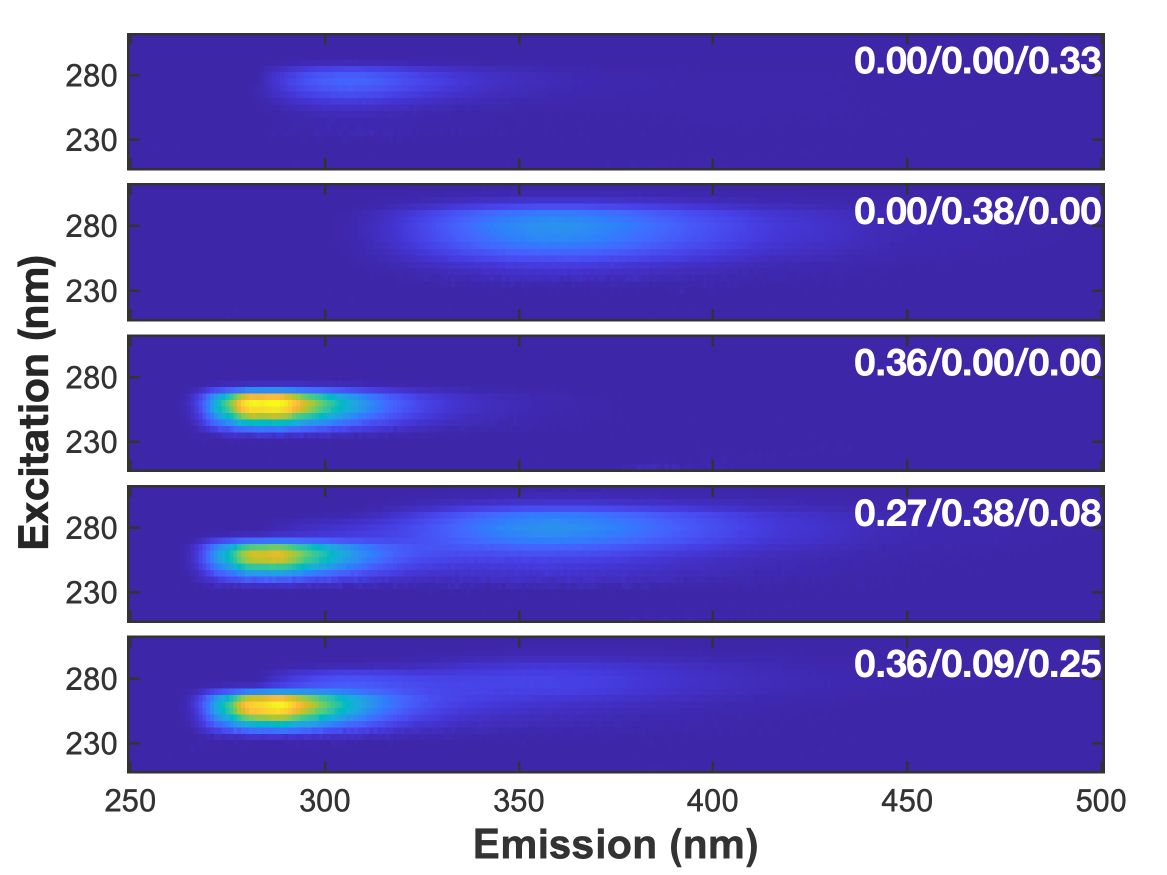}
    \end{minipage}
    \hfill
    \begin{minipage}{0.48\textwidth}
        \centering
        \includegraphics[width=\linewidth]{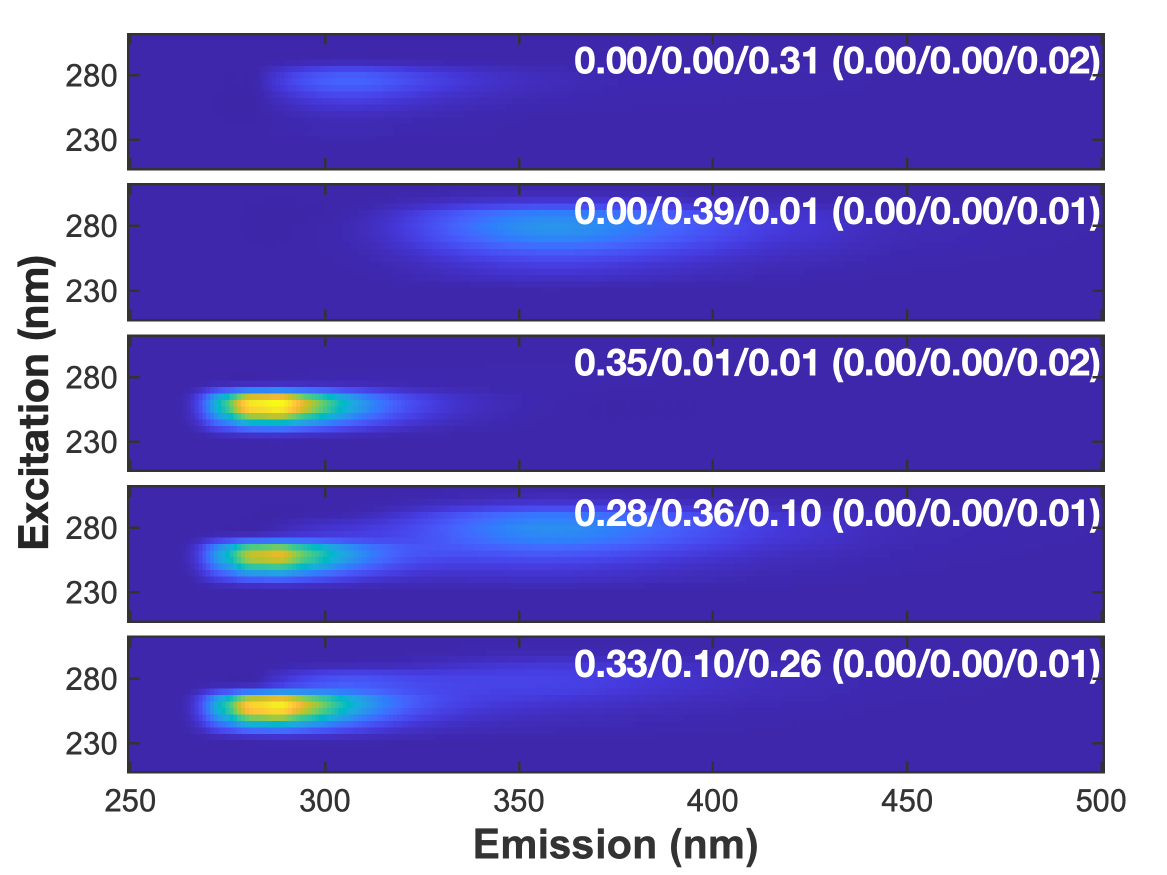}
    \end{minipage}
    \caption{Observed and reconstructed EEM profiles for the first five samples of the Chemical Mixture data set. Left: observed profiles, with labels giving the column-normalized concentrations of phenylalanine, Trp--Gly, and Val--Tyr--Val, respectively. Right: mean reconstructions across repetitions that select rank three. Labels give the means and standard deviations of the sample-mode factor coefficients after component matching.}
    \label{fig:eem}
\end{figure}

Finally, we examine whether the rank-three decompositions selected by SIRI reflect the known composition of the Chemical Mixture samples. The sample-mode factor coefficients describe how the contribution of each component varies across samples, allowing comparison with the known concentration patterns. Figure~\ref{fig:eem} compares the observed EEM profiles for the first five samples with the mean reconstructions from repetitions selecting rank three. After matching components across repetitions, we report the means and standard deviations of the sample-mode factor coefficients and compare them with the column-normalized compound concentrations. The reconstructed profiles reproduce the main emission--excitation patterns in the observed data. The first three samples each contain a single compound, and their estimated coefficients are concentrated in the corresponding component. For the two mixed samples, the coefficients follow the known concentration patterns. The small standard deviations further indicate that these patterns are reproducible across repetitions. Together, these results support the chemical interpretation of the fitted components.

\subsection{Application to ECG-Based Age Prediction}
\begin{figure}[htbp]
    \centering
    \includegraphics[width=\textwidth]{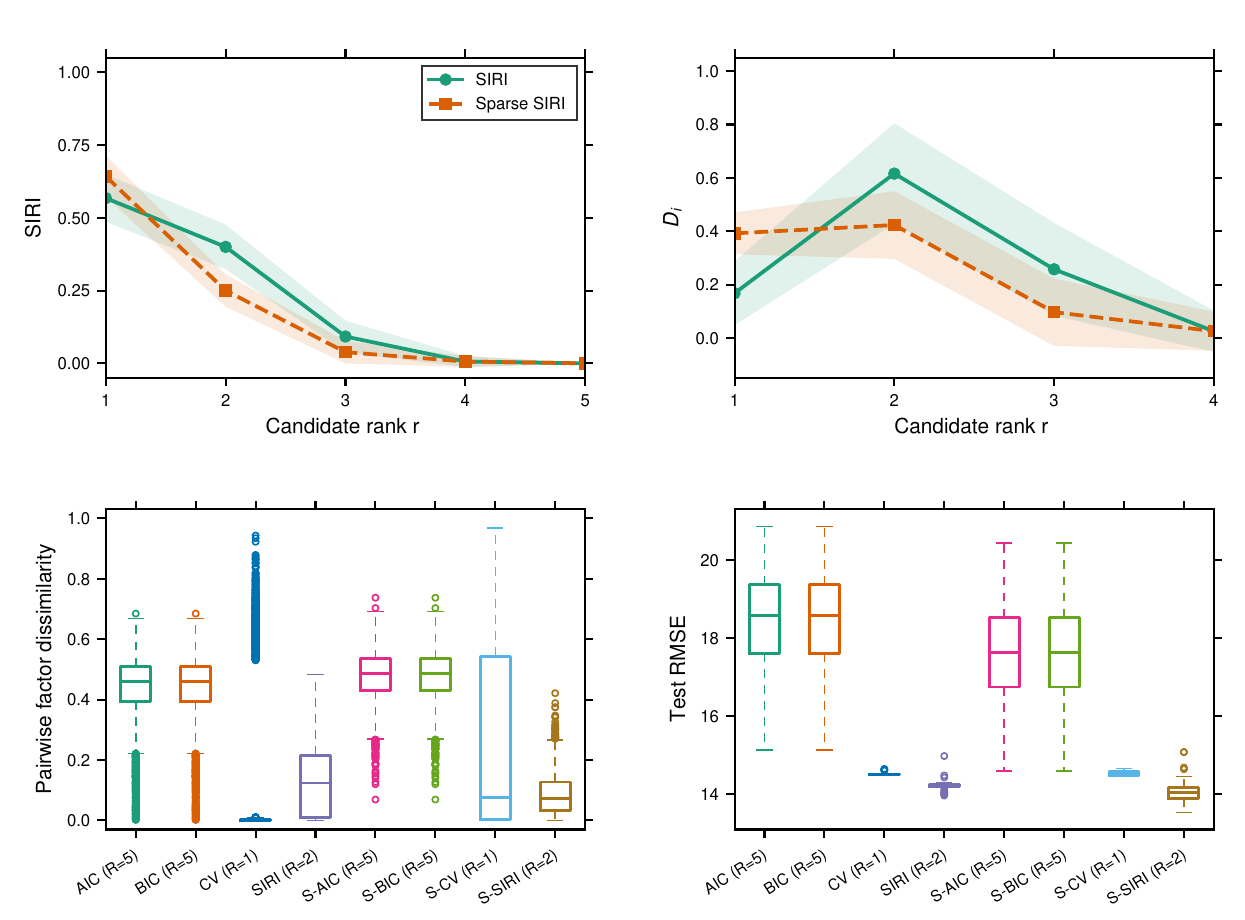}
    \caption{Rank selection, factor reproducibility, and prediction errors for the ECG data set across 100 repetitions. Top left and right: mean SIRI and $D_i$ curves, respectively, with shaded bands showing one standard deviation. Bottom left: pairwise factor dissimilarities across repetitions. Bottom right: test RMSE. The boxplots use repetitions selecting each method's most frequently selected rank, indicated in parentheses. The prefix S- denotes the sparse model.}
    \label{fig:sph}
\end{figure}

We apply SIRI to age prediction using the electrocardiogram (ECG) data set, a large-scale 12-lead ECG database \citep{liu2022large}. We retain one ECG from each of 600 patients, using 480 for training and 120 for testing. For each ECG, we divide the first 10 seconds of eight leads into four nonoverlapping windows and construct a \(24\times8\times4\) predictor tensor from log-transformed spectral power in 24 frequency bands. We use these tensors as predictors and patient age in years as the response in Gaussian regression models with dense and sparse coefficient tensors. We compare SIRI with AIC, BIC, and CV over candidate ranks \(\{1,\ldots,5\}\). We repeat the fitting procedure 100 times, using \(T=20\) independently initialized fits at each candidate rank for SIRI. For the sparse model, the regularization parameter is selected by five-fold CV at each candidate rank. The training and test sets and the five CV folds are fixed across repetitions. No reference rank is available for this application. We average the SIRI and $D_i$ curves over the 100 repetitions. For each method, we assess factor reproducibility and compare test root mean squared error (RMSE) using the repetitions in which it selects its most frequent rank (Figure~\ref{fig:sph}).

The mean SIRI curves decrease as the candidate rank increases, and the mean $D_i$ curves attain their maxima at rank two in both models. This is consistent with SIRI selecting rank two most frequently, whereas AIC and BIC most frequently select rank five and CV most frequently selects rank one. At their respective most frequently selected ranks, AIC and BIC have higher mean test RMSE than SIRI in both models, suggesting that the rank-five models may overfit. SIRI also has lower mean test RMSE than CV in both models. In terms of factor reproducibility, SIRI has lower mean pairwise factor dissimilarity than AIC and BIC. In the dense model, most CV factor dissimilarities are close to zero, but the boxplot shows many large outliers that are absent for SIRI. In the sparse model, SIRI has more concentrated factor dissimilarities and a lower mean dissimilarity than CV, although it selects a higher rank. These results support the rank choices made by SIRI in terms of both factor reproducibility and prediction performance. Two further applications to predicting protein content and gas turbine emissions are presented in Section S.4.4 of the Supplementary Material.